\documentclass[a4paper,USenglish,cleveref,autoref]{lipics-v2021}
\hideLIPIcs
\nolinenumbers
\usepackage[utf8]{inputenc}
\usepackage{tikz-cd}
\usetikzlibrary{arrows.meta,positioning,calc}
\newcommand{\R}{\mathbb{R}}

\usepackage{todonotes}

\usepackage[nolist]{acronym}
\makeatletter
\let\AC@verridelabel\@gobble
\makeatother
\acrodef{CRN}{chemical reaction network}
\acrodef{MIN}{\emph{microbial interaction network}}
\acrodefindefinite{MIN}{a}{a}
\acrodef{QS}{quorum sensing}

\newcommand{\badgepath}{badges}
\usepackage{verified-badges}
\newcommand{\leanrepo}{BioDisCo/lean-CodependentMicrobialConsortia}
\newcommand{\leanbaseurl}{https://github.com/\leanrepo/blob/main/CoCulture}
\newcommand{\leanthm}[1]{\leanproof{\leanbaseurl/Paper/#1.lean}}
\newcommand{\leandef}[2]{\leanformalized{\leanbaseurl/#1.lean\#L#2}}

\title{Brief Announcement: On the Linearity of the Number of Mediators of Co-dependent Microbial Consortia}
\titlerunning{On the linearity of the needs of co-dependent microbial consortia}
\author{Matthias Függer}{Université Paris-Saclay, CNRS, ENS Paris-Saclay, Laboratoire Méthodes Formelles, Gif-sur-Yvette, France}{mfuegger@lmf.cnrs.fr}{https://orcid.org/0000-0001-5765-0301}{}
\author{Thomas Nowak}{Université Paris-Saclay, CNRS, ENS Paris-Saclay, Laboratoire Méthodes Formelles, Gif-sur-Yvette, France \and Institut Universitaire de France, Paris, France}{thomas@thomasnowak.net}{https://orcid.org/0000-0003-1690-9342}{}
\author{Noé Vincent}{Université Paris-Saclay, CNRS, ENS Paris-Saclay, Laboratoire Méthodes Formelles, Gif-sur-Yvette, France}{noe.vincent@ens-rennes.fr}{}{}
\authorrunning{M. Függer, T. Nowak, and N. Vincent}
\Copyright{Matthias Függer, Thomas Nowak, and Noé Vincent}

\ccsdesc[500]{Theory of computation~Distributed computing models}
\ccsdesc[500]{Applied computing~Computational biology}

\keywords{Microbial consortia, chemical reaction networks, co-dependence, lower bounds, mutualism}

\newif\ifINLINEPROOFS
\INLINEPROOFSfalse
\begin{document}

\makeatletter
\newcommand{\showproof}[1]{\ifINLINEPROOFS\csname proofbody@#1\endcsname\fi}

\newcommand{\proofbody@bound}{%
\begin{proof}[Proof of \Cref{thm:bound}]

Consider a co-dependent microbial consortium. 
Let $c=(y,z)$ be an all-alive non-declining configuration, and write $v_s=e_s(c)$ for
every strain~$s$. For the sake of contradiction, let us build a mixed non-declining 
configuration. The proof is in two steps.

\subparagraph*{Step 1, the kernel of $(v_s)_s$ is made of constant vectors.}
Formally, we show : 
\begin{equation}\label{eq:kernisconstant}
\sum_{s\in S}d_s\,v_s\neq0 \text{ for every non-constant } d\in\R^S
\end{equation}
Assume otherwise. Let $d\in \R^S$ be non constant such that $\sum_{s\in S}d_s\,v_s = 0$. If~$d$ has no negative entry, then~$-d$ has
one because~$d$ is not constant. Replacing~$d$ with~$-d$ if necessary, we may
thus assume that~$d_{s_0}<0$ for a strain~$s_0$ that minimizes~$d$. Since~$d$
is not constant, some strain~$s_1$ satisfies $d_{s_1}>d_{s_0}$. Set
$t=-1/d_{s_0}>0$ and $w_s=1+t\,d_s$ for every strain~$s$. Then~$w_s\ge0$ for
every strain~$s$, $w_{s_0}=0$, and~$w_{s_1}>0$. Let $c'=(y',z)$ with
$y'_s=w_s\,y_s$ for every strain~$s$. By \Cref{lem:linear}, we have
$\dot y'_s=w_s\,\dot y_s \ge 0 $ for every strain~$s$. Moreover,
\[
  \dot z'_p
  =\sum_{s\in S}w_s\,(v_s)_p-\delta_pz_p
  =\dot z_p+t\sum_{s\in S}d_s\,(v_s)_p
  =\dot z_p
\]
for every mediator~$p$. Hence~$c'$ is a non-declining configuration. Strain~$s_0$ is absent in~$c'$
because~$w_{s_0}=0$, and strain~$s_1$ is present in~$c'$ because~$w_{s_1}>0$
and~$s_1$ is present in~$c$. The configuration~$c'$ is thus mixed, which
contradicts co-dependence.

\subparagraph*{Step 2, $(1,...,1)^T \in \R^S$ is not in the kernel of $(v_s)_s$.} Formally we prove: \begin{equation}\label{eq:hunsnotinkern}
\sum_{s\in S}v_s\neq0
\end{equation}
Assume otherwise. By
\Cref{lem:linear}, $0=\dot z_p=-\delta_pz_p$ for every mediator~$p$. Since
$\delta_p>0$, this gives~$z=0$. A reaction which consumes a mediator then has a zero flux. Indeed, reaction ~$r$ with
$(a_r)_p>0$ for some mediator~$p$, has flux $k_r\,c^{a_r}=0$ because $z_p^{(a_r)_p} = 0$. Every reaction
with nonzero flux therefore satisfies $(b_r-a_r)_p=(b_r)_p\ge0$ for all
mediators~$p$. Given the definition of $e_s(c)$ \ref{def:exvec}, we get that ~$v_s\ge0$ for every strain~$s$. Together with
$\sum_{s\in S}v_s=0$, this gives~$v_s=0$ for every strain~$s$. 
Since~$n\ge2$,
the indicator vector of a single strain $d = (0\dots0,1,0\dots 0)^T \in \mathbb{R}^n$ is not constant. It satisfies
$\sum_{s\in S}d_s\,v_s=0$, which contradicts the first step.

Finally, let~$d\in\R^S$ satisfy $\sum_{s\in S}d_s\,v_s=0$. By the first step (\cref{eq:kernisconstant}),
$d=\kappa\mathbf 1$ for some~$\kappa\in\R$, and then
$\kappa\sum_{s\in S}v_s=0$. By the second step (\cref{eq:hunsnotinkern}), $\kappa=0$. The vectors~$v_s$
are thus linearly independent in~$\R^M$, which implies~$n\le m$.
\end{proof}
}

\newcommand{\allproofs}{%
  \csname proofbody@bound\endcsname
}
\makeatother

\maketitle

\begin{abstract}
We call a microbial consortium \emph{co-dependent} if
each member strain thrives only if every member strain does. We use a chemical
reaction network with mass-action kinetics to model~$n$ strains exchanging~$m$
diffusible mediators, such as molecules or viruses, in a well-mixed
environment. We show that a co-dependent
consortium of~$n\ge2$ strains needs~$m\ge n$ mediators, and that this bound
is tight for every~$n$. Co-dependence constrains the non-declining configurations, in which
the mediators are at steady state while the strains may grow.
The result rests on two
assumptions. First, strains interact only through the mediators: every reaction
has at most one cell among its reactants, which excludes direct interactions
between cells such as contact-dependent killing. Second, because we do not consider systems where
the strains' concentrations may decline, co-dependence does not capture coexistence along oscillations.
\end{abstract}

\section{Introduction}

In a co-culture, several microbial strains grow in a common environment. Such
communities occur in nature, for example in kombucha~\cite{may2019kombucha},
and they can also be engineered. In engineered consortia with \ac{QS}-mediated
bacteriocins~\cite{karkaria2021automated}, some strains may produce toxins
that target other strains. Inhibition of toxin production depends on the
density of cells that produce a particular \ac{QS} molecule. Another mechanism is engineered
auxotrophy~\cite{muller2023synthetic}, in which changes to the strains'
metabolic pathways prevent them from producing specific substances.
We study \emph{co-dependent} consortia in which each strain can thrive only
if the others grow. These interactions are examples of obligate
mutualism~\cite{boucher1982ecology}.

Strains interact by releasing and consuming diffusible
\emph{mediators}~\cite{momeni2017lotka}, such as nutrients, toxins,
signaling molecules, or viruses. This
raises the question of how many distinct mediators a co-dependent consortium
of~$n$ strains needs. The question resembles symmetry breaking in
distributed computing. In anonymous networks, many tasks cannot be solved
without distinct identifiers~\cite{angluin1980local}, and which tasks can be
solved locally depends on the identifiers~\cite{naor1993can}. Population
protocols model computation by anonymous agents in a well-mixed
population~\cite{angluin2006computation}. Keeping every strain of a
consortium alive is a balancing problem, related to uniform
partition~\cite{yasumi2019uniform} and population
stability~\cite{goldwasser2018population} in this model.
In a consortium, the mediators are
the only means by which a strain can depend on the others. From an analysis
of engineered consortia~\cite{karkaria2021automated}, we developed the hypothesis
that mediators in the biological system must play a role similar to that of
identifiers in networks.

\subparagraph*{Contribution.}
We model a consortium as a \ac{CRN} with mass-action
kinetics in a well-mixed bioreactor, in which strains reproduce by consuming
mediators and produce mediators for the others (\Cref{sec:model}). The model
also includes phenotype switching, where a cell can switch between states, 
which captures susceptibility and resistance to \ac{QS}-regulated
bacteriocins. Co-dependence requires that the strains can sustain
themselves together, but that no proper subset of them can. We define
sustainability via non-declining configurations, in which the mediators
are at steady state while the strains may grow. We show that a co-dependent consortium
of~$n\ge2$ strains needs~$m\ge n$ mediators, and this
bound is tight for every~$n$ (\Cref{sec:results}). The proof rests on one
structural property: once the mediator concentrations are fixed, the dynamics
is linear in the strain concentrations. A vector in the kernel of the matrix
of exchange vectors thus rescales the strains of an all-alive configuration until one
strain vanishes while another one survives. We also show that the bound fails if co-dependence
excludes only mixed equilibria instead of all mixed non-declining configurations.

Results marked with \leanthm{MediatorBound} have machine-checked proofs in
Lean~4 with Mathlib. Badges of the form \leandef{Library/MassAction}{60} on
definitions link to their formal counterparts. 
The Lean proofs are available in the
\href{https://github.com/\leanrepo}{\expandafter\nolinkurl\expandafter{\leanrepo}} GitHub repository.

\section{Model}\label{sec:model}

We use \acp{CRN} with mass-action
kinetics~\cite{feinberg2019foundations}. A \ac{CRN} consists of a finite set~$\mathcal S$
of species and a finite set of reactions. A reaction~$r$ turns
its reactant complex $a_r\in\R_{\ge0}^{\mathcal S}$ into its product complex
$b_r\in\R_{\ge0}^{\mathcal S}$ and has a rate constant~$k_r>0$. A
configuration $c\in\R_{\ge0}^{\mathcal S}$ evolves according to
\[
  \dot c=\sum_r k_r\,c^{a_r}\,(b_r-a_r)\enspace,
  \qquad\text{where }c^{a}=\prod_{x\in\mathcal S}c_x^{a_x}
  \text{ and }0^0=1\enspace.
\]

\subparagraph*{Microbial interaction networks.}
\Iac{MIN}~\leandef{Models/MINPS}{28} has a set~$S$ of~$n$ strains and a set~$M$
of~$m$ mediators, some of which are toxins~$T\subseteq M$. Each strain~$s\in S$
has a finite nonempty set~$H_s$ of phenotypes, the sets~$H_s$ are
pairwise disjoint, and the species are~$\mathcal S=H\sqcup M$ with
$H=\bigsqcup_{s\in S}H_s$. A phenotype~$i\in H_s$ has a unique reproduction
reaction $i+A_i\to2i$ and, for some mediators~$p\in M$, a production reaction
$i+A_{i,p}\to i+p$, where $A_i\in\R_{\ge0}^{M}$ and
$A_{i,p}\in\R_{\ge0}^M$: strains consume and produce mediators, but never
other strains. Upon a signal~$q\in M$, phenotype~$i$ may switch to another
phenotype $j\in H_s\setminus\{i\}$ of the same strain by~$i+q\to j$, and a
poison~$x\in P$ may kill it by~$i+x\to\emptyset$. Switching and poisoning
capture \ac{QS}-regulated bacteriocins. Every species~$x\in\mathcal S$ decays
by~$x\to\emptyset$ with rate constant~$\delta_x>0$. Any phenotype may produce
or consume any mediator. This reflects that strains can be engineered to
produce or not produce any product, possibly through metabolic chains of any
length. For simplicity of notation, we identify a strain that has a single 
phenotype with this phenotype.

\subparagraph*{Linearity in the strains.}
We write a configuration as $c=(y,z)$, where $z\in\R_{\ge0}^M$ contains the
mediator concentrations and $y_s=(c_i)_{i\in H_s}$ contains the
concentrations of the phenotypes of strain~$s$. Strain~$s$ is
\emph{present} in~$c$ if~$y_s\neq0$, and \emph{absent} otherwise. Every
reaction other than the decay of a mediator has exactly one reactant in~$H$,
and this reactant has coefficient~$1$. We say that the reaction
\emph{belongs} to the strain of this reactant. The \emph{exchange
vector} $e_s(c)$ of strain~$s$ in configuration~$c$ is the net
effect of its reactions on the mediators:
\[
  e_s(c)=\sum_{r\text{ belongs to }s}k_r\,c^{a_r}\,(b_r-a_r)|_M
  \ \in\R^M\enspace.
\]\label{def:exvec}

\begin{lemma}[\leanthm{Linearity}]\label{lem:linear}
In \iac{MIN}, the mediator concentrations evolve according to
\[
  \dot z_p=\sum_{s\in S}\bigl(e_s(c)\bigr)_p-\delta_pz_p
  \quad\text{for all }p\in M\enspace.
\]
Moreover, for every strain~$s$ and fixed~$z$, both~$e_s(c)$ and~$\dot y_s$
depend only on~$y_s$, and they are linear in~$y_s$.
\end{lemma}
\showproof{prelimlinear}

\begin{proof}
A reaction that changes a mediator concentration is either the decay of
this mediator or belongs to some strain, which shows the first claim. A
reaction~$r$ belonging to~$s$ has flux $k_r\,c_i\,z^{a_r|_M}$, where~$c_i$ is
the concentration of its reactant in~$H$. For fixed~$z$, this flux is
linear in~$y_s$. Since switching stays within~$H_s$, only reactions
belonging to~$s$ change~$y_s$, which shows the second claim.
\end{proof}

\subparagraph*{Co-dependence.}
A configuration $c=(y,z)$ is \emph{non-declining}
if~$\dot y\ge0$ and~$\dot z=0$. Non-declining configurations reflect the usual separation of time
scales, in which mediators equilibrate much faster than populations grow. A
configuration is \emph{all-alive} if every strain is present, \emph{all-dead}
if every strain is absent, and \emph{mixed} otherwise. A network is
\emph{co-dependent}~\leandef{Library/Consortium}{145} if it has an all-alive
non-declining configuration and none of its non-declining configurations is mixed. In other
words, the strains can sustain themselves together, but no proper nonempty
subset of them can sustain itself without the others.

\bigskip

The model assumes a well-mixed environment, in which every species interacts
with every other species, and mass-action kinetics in which every reaction
has at most one cell among its reactants. Reactions between two cells, such
as contact-dependent killing or crowding, and spatial structure are outside
the model. Moreover, no mediator is supplied from outside: the only reactions
without a cell among their reactants are the mediator decays. Finally,
no concentration declines in a non-declining configuration, so co-dependence does not
capture strains that coexist along an oscillation, in which every non-constant
concentration declines at some times.

\section{Results}\label{sec:results}

\begin{theorem}[\leanthm{MediatorBound}]\label{thm:bound}
Let~$n\ge2$. In a co-dependent \ac{MIN}, the exchange vectors~$e_s(c)$,
$s\in S$, are linearly independent at every all-alive non-declining configuration~$c$.
In particular, the network has~$m\ge n$ mediators.
\end{theorem}

\showproof{bound}
The proof is based on contradiction, it starts from an all-alive non-declining configuration $c=(y,z)$ and rescales
the strains. For weights $w\in\R_{\ge0}^S$, the configuration
$c'=((w_sy_s)_{s\in S},z)$ satisfies $\dot y'_s=w_s\,\dot y_s$ by
\Cref{lem:linear}, and its mediator derivatives are
\[
  \dot z'_p=\dot z_p+\sum_{s\in S}(w_s-1)\,\bigl(e_s(c)\bigr)_p\enspace.
\]
If $\sum_sd_s\,e_s(c)=0$ for a non-constant~$d\in\R^S$, then
$w=\mathbf 1+t\cdot d$ is nonnegative with a zero and a positive entry for a
suitable~$t\in\R$. Then~$c'$ is a mixed non-declining configuration, which
contradicts co-dependence. Hence every vector in the kernel of the matrix
$(e_s(c))_{s\in S}$ is constant. It remains to show that
$\sum_se_s(c)\neq0$. Otherwise, $\dot z_p=-\delta_pz_p$ by \Cref{lem:linear},
and~$\dot z=0$ forces~$z=0$. With all mediators absent, no reaction consumes
a mediator, so all exchange vectors are nonnegative and thus zero. Since~$n\ge2$,
the indicator vector of a single strain is then a non-constant
kernel vector. The full proof is in \Cref{app:proofs}. The same proof gives the
bound if non-declining configurations are replaced by configurations with~$\dot y\ge0$
and~$\dot z\ge0$, or by \emph{equilibria}, in which~$\dot y=0$
and~$\dot z=0$.

The bound of \Cref{thm:bound} is tight for every~$n$ as shown by the following example:

\begin{example}[\leanthm{CyclicExample}]\label{ex:cyclic}
Let~$n\ge1$, and consider the \ac{MIN} with strains $s_0,\dots,s_{n-1}$ and
mediators $p_0,\dots,p_{n-1}$. The reactions $s_k+p_k\to2s_k$ and
$s_k\to s_k+p_{k+1}$ both have rate constant~$2$, with indices taken modulo~$n$.
Every species decays with rate constant~$1$ (\cref{fig:examples}, left).
The network evolves according to
\[
  \dot y_k=y_k\,(2z_k-1)
  \quad\text{and}\quad
  \dot z_k=2y_{k-1}-2y_kz_k-z_k\enspace.
\]
The configuration in which every concentration is~$1/2$ is an all-alive
non-declining configuration. Now let~$c$ be a non-declining configuration in which~$s_{k-1}$ is
absent. Then $0=\dot z_k=-(2y_k+1)\,z_k$ gives~$z_k=0$, and then
$0\le\dot y_k=-y_k$ gives~$y_k=0$. Repeating this argument around the cycle
shows that every strain is absent in~$c$. Hence no non-declining configuration is mixed, and the network is
co-dependent, with~$m=n$.
\end{example}
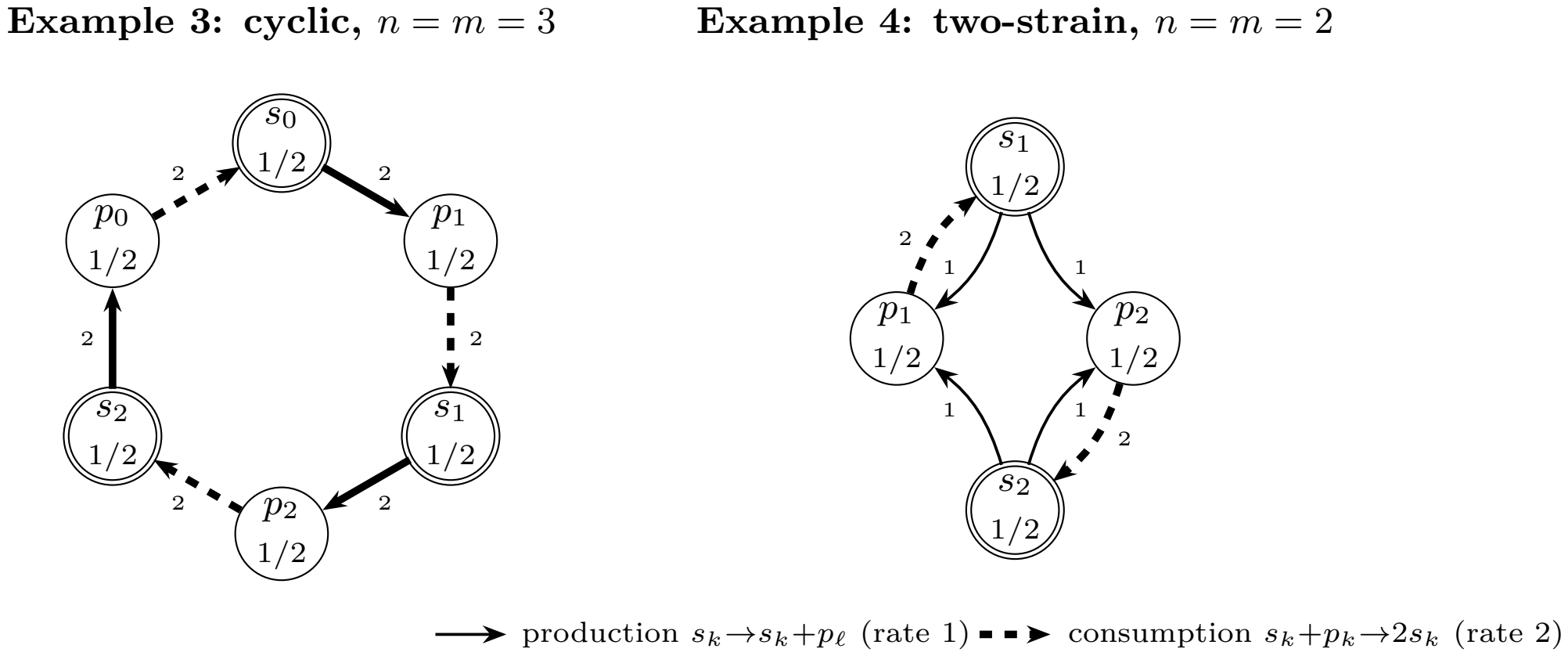
\begin{figure}[t]
\centering
\begin{tikzpicture}[
  font=\small,
  strain/.style={circle,draw,double,double distance=0.8pt,fill=white,text=black,
                 align=center,inner sep=0.5pt,minimum size=21pt},
  med/.style={circle,draw,fill=white,align=center,inner sep=0.5pt,minimum size=21pt},
  prod/.style={-{Stealth[length=2mm]}},
  cons/.style={-{Stealth[length=2mm]},dashed},
  k1/.style={line width=0.7pt},   % rate constant 1
  k2/.style={line width=1.8pt},   % rate constant 2
  rl/.style={font=\tiny,fill=white,inner sep=0.5pt}
]
% ================= Panel A: \Cref{ex:cyclic}, n=3, all rates 2 =================
\begin{scope}[local bounding box=A]
  \def\R{1.65}
  \node[strain] (s0) at (90:\R)   {$s_0$\\[0pt]\scriptsize $1/2$};
  \node[med]    (p1) at (30:\R)   {$p_1$\\[0pt]\scriptsize $1/2$};
  \node[strain] (s1) at (-30:\R)  {$s_1$\\[0pt]\scriptsize $1/2$};
  \node[med]    (p2) at (-90:\R)  {$p_2$\\[0pt]\scriptsize $1/2$};
  \node[strain] (s2) at (-150:\R) {$s_2$\\[0pt]\scriptsize $1/2$};
  \node[med]    (p0) at (150:\R)  {$p_0$\\[0pt]\scriptsize $1/2$};
  \draw[prod,k2] (s0) -- node[rl,above right = 2pt]{$2$}  (p1);
  \draw[cons,k2] (p1) -- node[rl,right = 3pt]{$2$}        (s1);
  \draw[prod,k2] (s1) -- node[rl,below right = 2pt]{$2$}  (p2);
  \draw[cons,k2] (p2) -- node[rl,below left = 2pt]{$2$}        (s2);
  \draw[prod,k2] (s2) -- node[rl,left = 3pt]{$2$}   (p0);
  \draw[cons,k2] (p0) -- node[rl,above left = 2pt ]{$2$}         (s0);
\end{scope}
% ================= Panel B: \Cref{ex:twoStrain}, consumption k=2, production k=1 =================
\begin{scope}[xshift=5.2cm, local bounding box=B]
  \node[strain] (t1) at (1.0, 1.45) {$s_1$\\[0pt]\scriptsize $1/2$};
  \node[strain] (t2) at (1.0,-1.45) {$s_2$\\[0pt]\scriptsize $1/2$};
  \node[med]    (q1) at (0,0)       {$p_1$\\[0pt]\scriptsize $1/2$};
  \node[med]    (q2) at (2.0,0)     {$p_2$\\[0pt]\scriptsize $1/2$};
  \draw[prod,k1] (t1) to[bend left=18]  node[rl,left=4pt]{$1$}  (q1);
  \draw[prod,k1] (t1) to[bend right=18] node[rl,right=4pt]{$1$} (q2);
  \draw[prod,k1] (t2) to[bend left=18]  node[rl,right=4pt]{$1$} (q2);
  \draw[prod,k1] (t2) to[bend right=18] node[rl,left=4pt]{$1$}  (q1);
  \draw[cons,k2] (q1) to[bend left=18] node[rl,left=4pt]{$2$}  (t1);
  \draw[cons,k2] (q2) to[bend left=18] node[rl,right=4pt]{$2$} (t2);
\end{scope}

\coordinate (titleline) at ([yshift=10pt]A.north);
\node[font=\small\bfseries,anchor=south] at (titleline)
  {\Cref{ex:cyclic}: cyclic, $n=m=3$};
\node[font=\small\bfseries,anchor=south] at (B.center |- titleline)
  {\Cref{ex:twoStrain}: two-strain, $n=m=2$};
\begin{scope}[yshift=-2.5cm, xshift=1.3cm]
  \draw[prod,k1] (0,0) -- (0.6,0) node[right,black,font=\scriptsize]
    {production $s_k{\to}s_k{+}p_\ell$ (rate $1$)};
  \draw[cons,k2] (4.6,0) -- (5.2,0) node[right,black,font=\scriptsize]
    {consumption $s_k{+}p_k{\to}2s_k$ (rate $2$)};
\end{scope}
\end{tikzpicture}
\caption{The graphs defined by ($(e_s(c))_{s\in S}$) from \cref{ex:cyclic} and \cref{ex:twoStrain} in their initial all-alive
configuration (every concentration $1/2$, shown inside the nodes; strains
double-circled, mediators single-circled). }
\label{fig:examples}
\end{figure}

In \Cref{ex:cyclic}, each strain has a private mediator, which only it
consumes and only its predecessor produces. The following example shows that
a private mediator is unnecessary.

\begin{example}[\leanthm{TwoStrainExample}]\label{ex:twoStrain}
Consider the \ac{MIN} with strains~$s_1,s_2$ and mediators~$p_1,p_2$, whose
reactions are $s_k+p_k\to2s_k$ with rate constant~$2$ and $s_k\to s_k+p_\ell$
with rate constant~$1$ for all $k,\ell\in\{1,2\}$, and decay with rate
constant~$1$ for every species (\cref{fig:examples}, right). Writing~$y_k$ and~$z_k$ for the
concentrations of~$s_k$ and~$p_k$, respectively, we obtain
\[
  \dot y_k=y_k\,(2z_k-1)
  \quad\text{and}\quad
  \dot z_k=y_1+y_2-2y_kz_k-z_k\enspace.
\]
The configuration in which every concentration is~$1/2$ is an all-alive
non-declining configuration. Now let~$c$ be a non-declining configuration in which~$s_2$ is
absent. Then $0\le\dot y_1=\dot y_1+\dot z_1=y_2-z_1=-z_1$ gives~$z_1=0$, and
then $0\le\dot y_1=-y_1$ gives~$y_1=0$. By symmetry, no non-declining configuration is
mixed, and the network is co-dependent, with~$m=n=2$.
\end{example}

In \Cref{ex:twoStrain}, both strains produce both mediators. A co-dependent
consortium thus does not need to assign a private mediator to each strain,
even though it needs as many mediators as strains.

Co-dependence is defined with non-declining configurations both for the all-alive configuration and for
the excluded mixed configurations. \Cref{thm:bound} fails if only mixed equilibria are
excluded.

\begin{example}[\leanthm{MismatchExample}]\label{ex:mismatch}
Consider the \ac{MIN} with strains~$s_1,s_2$ and no mediators, whose reactions are
$s_k\to2s_k$ with rate constant~$2$ and decay with rate constant~$1$. Its
dynamics is~$\dot y_k=y_k$. The configuration in which every concentration
is~$1$ is all-alive and non-declining, since there are no mediators, and
every equilibrium is all-dead. Hence an all-alive non-declining configuration exists
and no equilibrium is mixed, yet $m=0<n=2$.
\end{example}

\section{Discussion}

\Cref{thm:bound} shows that co-dependence requires at least as many
mediators as strains. From the
point of view of distributed computing, this supports our hypothesis that
co-dependence requires something like an assignment of unique identifiers to
strains. \Cref{ex:twoStrain} shows that this assignment concerns the number of
mediators rather than private mediators for each strain.

Several follow-up questions remain. First, the proofs rely on reactions that have
at most one cell among their reactants. More general \acp{CRN} \cite{angeles2021spatio},
for example with crowding or with contact between cells, may change the bound.
Second, no mediator is supplied from outside, whereas a chemostat
continuously feeds nutrients. With supply reactions~$\emptyset\to p$, the
first part of the proof of \Cref{thm:bound} still shows that every vector in
the kernel of the matrix $(e_s(c))_{s\in S}$ is constant, which gives~$m\ge n-1$~\leanthm{SupplyBound}.
The second part fails, since the mediators
no longer vanish when the exchange vectors sum to zero. It is open whether~$m\ge n$
holds with a supply. Third, we considered non-declining configurations, whereas
natural and laboratory populations often oscillate~\cite{kendall1999populations,ross2025metabolic}.
\Cref{ex:mismatch} shows that such weaker notions of coexistence require
additional assumptions. 
Fourth, \cref{fig:examples} illustrates our intuition that this biological problem awaits for a graph-theoretical 
interpretation, which would require supplementary work.
Fifth, we considered a perfect
bioreactor, in which the interaction graph is complete. Consortia are often
spatially structured~\cite{gupta2020investigating}, and
migration between environments strongly affects population
dynamics~\cite{fruet2026environment}. It is open how the structure of the
interaction graph affects the bound. Finally, \Cref{thm:bound} implies that
large consortia need large alphabets of mediators. DNA
messaging~\cite{marken2023addressable,pujar2025phage} could provide such alphabets and thus
unique identifiers.

\subparagraph*{Use of generative AI.}
We used Mistral Large 4 LeChonk, Anthropic's Opus 5.5, and OpenAI's
ChatGPT Astra 6.2 to create the Lean
formalization. The formalization also helped us discard unfruitful attempts
and suggested an approach to proving the bound for configurations in which no
concentration declines. We then extended and restructured the proof ourselves.
We have no ties to these
companies other than being users of their services.

\newcommand{\BooleanAbstraction}{%
In this section, we present results about a Boolean abstraction of the problem. 
We consider this attempt as unfruitful, mainly because the transfer theorem between ODE semantics 
and the Boolean abstraction showed false in its current shape (see counter example: \cref{transferCounterexample}).
Those results remain interesting because they use similar (yet simpler) tools as in the 
main part of the paper while paving the way for a combinatorial approach to the topic.
Also, they display that the choices made were not relevant enough, pruning out this 
modeling candidate. For simplicity of notations we use "ndc" to abbreviate non-declining configurations.

\subsection{Preliminary definitions and lemmas}

\begin{definition}[of prod, cons, ing sets]
Consider a MIN with $s\in S$, $s_i\in H_s$ and $x\in M$. Let $\mathcal{R}$ be the set of 
reactions and $\mathcal{R}_s$ be the set of reactions where the strain $s$ is involved in.
\begin{align}
s_i \in \mathrm{prod}(x) &\iff \exists (y,y') \in \mathcal{R}_{s_i} \colon (y'-y)_x > 0\\
s_i \in \mathrm{cons}(x) &\iff \exists (y,y') \in \mathcal{R}_{s_i} \colon (y'-y)_x < 0\\
x \in \mathrm{ing}(s_i) &\iff x\in A_i\\
x \in \mathrm{poison}(s_i) &\iff (s_i+x\to\emptyset)\in\mathcal R
\end{align}
\end{definition}

\begin{definition}[of exchange vectors]
For a phenotypic strain $s_i$, $e_{s_i}\in\{-1,0,1\}^M$ is defined by
\begin{equation}
(e_{s_i})_x = \begin{cases}
1 & \text{if } s_i \in \mathrm{prod}(x),\\
-1 & \text{if } s_i \in \mathrm{cons}(x) \text{ and } s_i \notin \mathrm{prod}(x),\\
0 & \text{otherwise}
\end{cases}
\end{equation}

\end{definition}

\begin{definition}[of Boolean non declining configurations ]
For a composition $c$ and $x \in H\sqcup M$, let $b_x(c) = 1 \text{ if }c_x > 0$.
For a strain $s \in S$ set $b_s(c) = \bigvee_{s_i \in s} b_{s_i}(c)$.

For a chemical $p \in M$:

\begin{equation}
\varphi_p = \Big[  b_p
           \to \big( b_p \land \bigvee_{s_i \in \mathrm{prod}(p)} b_{s_i} \big) \Big]
\end{equation}
For a phenotype $s_i$ (needs its ingredients, and none of its poisons may be present):
\begin{equation}
\varphi_{s_i} = \Big[ b_{s_i} \to \big( b_{s_i}
           \land \bigwedge_{p \in \mathrm{ing}(s_i)} b_p
           \land \bigwedge_{x \in \mathrm{poison}(s_i)} \neg b_x \big) \Big]
\end{equation}

For each switching reaction $s_i+q\to s_j$, Boolean non-declining configuration requires
\begin{equation*}
\varphi_{\mathrm{sw}} = \bigwedge_{s_i + q \to s_j \in \mathcal{R}}
                      \big[ (b_{s_i} \land b_q) \to b_{s_j} \big]
\end{equation*}

A Boolean non-declining configuration is
$
\psi = \Big( \bigwedge_{p \in M} \varphi_p \Big)
      \land \Big( \bigwedge_{s \in S} \bigwedge_{s_i \in s} \varphi_{s_i} \Big)
      \land \varphi_{\mathrm{sw}} 
$
\\

A MIN respects Boolean co-dependency iff
\begin{equation}
\forall c : \psi(c) \to \Big[ \big( \bigwedge_{s \in S} b_s(c) \big)
                           \lor \big( \bigwedge_{s \in S} \neg b_s(c) \big) \Big]
\end{equation}
and $\exists c^* : \psi(c^*) \land \bigwedge_{s \in S} b_s(c^*)$ (all-alive ndc).
\end{definition}

\begin{definition}[of chemical interaction graphs (BIN-RB)]
Let $\mathcal{B}$ be a BIN-RB, $c$ be a composition. We define the aggregated exchange 
vector of a strain $s$ as the ternary (Kleene) OR of its present phenotypes' vectors, 
under the following mapping $0\mapsto F$, $-1\mapsto U$, $1\mapsto T$:
\begin{align}
(e_s(c))_x &\;=\; \bigvee\nolimits^{K}_{s_i \in s, b_{s_i}(c) = \top} (e_{s_i})_x
\\ &\;=\; \begin{cases}
1 & \text{if } \exists s_i\in s, b_{s_i}(c) = \top,\ (e_{s_i})_x = 1,\\
-1 & \text{if } \left\{ s_i | (e_{s_i})_x = 1, b_{s_i} = \top\right\} = \emptyset \text{ and } \exists s_i\in s,\ b_{s_i}=\top,\ (e_{s_i})_x = -1,\\
0 & \text{otherwise.}
\end{cases}
\end{align}

 Using the aggregated exchange vectors $e_s(c)$, define $G_{\mathcal{B}}(c) = (S,M,E(c))$, a bipartite directed graph, by
\begin{align}
\forall s \in S, x \in M &: (s,x) \in E \iff (e_s(c))_x = 1\\
\forall s \in S, x \in M &: (x,s) \in E \iff (e_s(c))_x = -1
\end{align}
When $c$ is clear from context we write $G_{\mathcal{B}}$.
\end{definition}

\begin{lemma}[\leanthm{BINProofs}]\label{lemmaGraphSCRB}
If a MIN $\mathcal{B}$ respects Boolean co-dependency, then at every all-alive Boolean ndc $c^*$, $S$ 
is strongly connected in $G_{\mathcal{B}}(c^*)$.
\end{lemma}

\begin{proof}[Proof of Lemma~\ref{lemmaGraphSCRB}]
Fix any all-alive Boolean ndc $c^*$. If some strain cannot reach another, the set $C$ of strains reachable 
from the first is nonempty and proper. Remove all phenotypes of strains in $C$ and all chemicals having 
no present producer outside $C$ at $c^*$.

A retained present chemical still has a present producer. Consider a retained present phenotype with 
ingredient $p$. At $c^*$, $p$ was present and had a present producer. If $p$ were removed, this producer's 
strain would lie in $C$. The retained strain would have a present consumer and no present producer of $p$, 
giving a path through $p$ from $C$ to that strain. This contradicts the definition of $C$. Thus every required 
ingredient remains present. Removing chemicals preserves the absence of required poisons. A switching clause 
with a present source and signal retains its target because both endpoints belong to the same retained strain. 
The resulting state satisfies $\psi$ and has precisely the strains outside $C$ present, contradicting Boolean co-dependency.

\end{proof}

\begin{theorem}[\leanthm{BINProofs}]\label{mainRB}
In a bioreactor, any MIN reaching Boolean co-dependency has $m \ge n$.
\end{theorem}

\begin{proof}[Proof of Theorem~\ref{mainRB}]
Let $\mathcal{B}$ be a BIN-RB reaching Boolean co-dependency and let $c^*$ be an all-alive Boolean non declining state. By Lemma~\ref{lemmaGraphSCRB}, $S$ is strongly connected in $G_{\mathcal{B}}(c^*)$, hence
\begin{equation}
\forall s \in S, \exists x \in M \colon (s,x) \in E(c^*) .
\end{equation}
Assume for contradiction that $m<n$. The following statement cannot be true:
\begin{equation}
\forall s \in S, \exists x \in M \colon [(s,x) \in E(c^*)] \land \neg[\exists s' \in S \setminus \{s\} \colon (s',x) \in E(c^*)]
\end{equation}
otherwise there would be an injection from $S$ into $M$. Hence: $\exists s \in S, \forall x \in M$:
\begin{equation}
[(s,x) \in E(c^*)] \to [\exists s' \in S, s' \neq s \colon (s',x) \in E(c^*)] \label{exisUselessRB}
\end{equation}

Build $c'$ from $c^*$ by setting $b_{s_i}(c')=\bot$ for every phenotype $s_i \in s$, and keeping every other valuation unchanged.

Each present chemical retains a present producer, by~\eqref{exisUselessRB}. The retained phenotypes have the same ingredients and poisons, since no chemical valuation changes. If the source of a switching clause remains present, its target belongs to the same retained strain and the signal has its original valuation. Thus $\psi(c')$ holds.

But $c'$ has $b_s(c')=\bot$ (every phenotype of $s$ absent) while every $s'\neq s$ is still present, contradicting Boolean co-dependency. We conclude that $m \ge n$.
\end{proof}

\begin{lemma}[\leanthm{Transfer}]\label{transferCounterexample}
There is a MIN with no dual-role chemicals and viable phenotypes that satisfies ODE co-dependency and admits a mixed Boolean ndc.
\end{lemma}

\begin{proof}[Proof of Lemma~\ref{transferCounterexample}]
Use one phenotype per strain, no poisons and no switches. Label the strains $a,b$ and 
their respective reproduction ingredients $x,y$. Each strain produces each chemical with 
no chemical input. Set both reproduction rates to $2$, all four chemical production rates 
to $1$ and all decay rates to $1$. Writing each concentration by its species name, mass 
action gives
\[
 \dot a=a(2x-1),\qquad \dot b=b(2y-1),\qquad
 \dot a+\dot x=b-x,\qquad \dot b+\dot y=a-y.
\]
The composition $a=b=x=y=1/2$ is an equilibrium and witnesses viability of both phenotypes. 
If $a>0$ and $b=0$, non-decline of $a$ requires $x\geq 1/2$. Then $\dot a+\dot x=-x<0$. 
Interchanging the two strains excludes the other mixed case. Hence the ODE is co-dependent. 
The Boolean support $\{a,x,y\}$ satisfies $\psi$ because $a$ has its ingredient and produces 
both present chemicals. This support has exactly one strain present.
\end{proof}

\subsection{Discussion}

This last appendix summarizes our seminal works on a Boolean abstraction. This was
a very usefull tool to reflect on the co-dependence problem and understand the subtlety of it.
This attempt was unfruitful to qualify our hypothesis notably because the transfer theorem between ODE semantics 
and this Boolean abstraction was found to be false (see \cref{transferCounterexample}). The latter counterexample
is expecially interesting because it does respects two assumption we conceded, phenotypic viability ($\mu>\delta$) 
and the absence of chemicals being, at the same time, a toxin and consumed in a (re)production reaction.

}

\bibliographystyle{abbrv}
\bibliography{refs}

\appendix
\crefalias{section}{appendix}
\section{Proofs}\label{app:proofs}
\allproofs

\end{document}